\documentclass[
  reprint,
  aps,
  prl,
  superscriptaddress,
  amsmath,
  amssymb,
  nofootinbib
]{revtex4-2}

\usepackage{graphicx}
\usepackage{dcolumn}
\usepackage{bm}
\usepackage{physics}
\usepackage{mathtools}
\usepackage{microtype}
\usepackage{xcolor}
\usepackage{hyperref}
\usepackage{enumitem}
\usepackage{tikz}

\definecolor{datared}{HTML}{C0392B}

\newcommand{\ra}[2]{#1\!\rightarrow \!#2'}

\begin{document}

\title{Magneto-Optical Trapping with a Magnetically Insensitive Excited State}

\author{Forouzan Forouharmanesh}
\affiliation{Institute for Quantum Computing and Department of Physics and Astronomy, University of Waterloo,
Waterloo, Ontario N2L 3G1, Canada}

\author{Omar Hussein}
\thanks{These authors contributed equally to this work.}
\affiliation{Institute for Quantum Computing and Department of Physics and Astronomy, University of Waterloo,
Waterloo, Ontario N2L 3G1, Canada}

\author{Addison Okell}
\thanks{These authors contributed equally to this work.}
\affiliation{Institute for Quantum Computing and Department of Physics and Astronomy, University of Waterloo,
Waterloo, Ontario N2L 3G1, Canada}

\author{Paul Del Franco}
\affiliation{Institute for Quantum Computing and Department of Physics and Astronomy, University of Waterloo,
Waterloo, Ontario N2L 3G1, Canada}

\author{Maximus Jones}
\affiliation{Institute for Quantum Computing and Department of Physics and Astronomy, University of Waterloo,
Waterloo, Ontario N2L 3G1, Canada}

\author{Andrew Lagno}
\affiliation{Institute for Quantum Computing and Department of Physics and Astronomy, University of Waterloo,
Waterloo, Ontario N2L 3G1, Canada}

\author{Megan Byres}
\affiliation{Institute for Quantum Computing and Department of Physics and Astronomy, University of Waterloo,
Waterloo, Ontario N2L 3G1, Canada}

\author{Alan O. Jamison}
\email[Corresponding author: ]{alanj@uwaterloo.ca}
\affiliation{Institute for Quantum Computing and Department of Physics and Astronomy, University of Waterloo,
Waterloo, Ontario N2L 3G1, Canada}

\date{\today}

% ============================================================
% Abstract
% ============================================================
\begin{abstract}
The restoring force of a magneto-optical trap is conventionally
attributed to the Zeeman splitting of the excited state. Rate-equation theory predicts that it vanishes when the excited-state Landé $g$-factor is zero.
We show that this prediction fails by producing a blue-detuned type-II magneto-optical trap on the $6S_{1/2}(F{=}3) \rightarrow 6P_{3/2}(F'{=}3)$ transition in cesium, whose excited state has $|g_{F'}| < 10^{-3}$. Using a driven-damped trajectory method, we measure the restoring force and damping coefficient, comparing them with a conventional red-detuned type-I MOT on the $\ra{4}{5}$ transition in the same apparatus. Simulations trace the force to Zeeman shifts and coherences in the ground state. We also find that for large magnetic field gradients, the density increases due to a different trapping mechanism: a molasses that pumps into magnetically trappable states, resulting in a dynamic, optically pumped magnetic trap.

\end{abstract}

\maketitle

    For nearly 40 years, the magneto-optical trap (MOT) has been a key tool of atomic physics research \cite{Raab1987}, allowing atoms to be captured from hot atomic beams or room-temperature vapors and cooled to sub-millikelvin temperatures while being trapped. More recently, this powerful tool has been extended to molecules \cite{Barry2014,Truppe2017,Andereeg2017, Collopy2018,Vilas2022,Zeng2024,Padilla2025,Lasner2025}. MOTs are key to experiments in quantum simulation \cite{Bloch2012}, precision measurement \cite{Safranova2018}, and quantum computing \cite{Saffman2010}.
    
    The mechanism of a conventional MOT depends critically on the magnetic sensitivity of the atomic excited state. In the linear Zeeman shift regime, the difference in detuning for the transitions of two counter-propagating beams, one with $\sigma^+$ and the other with $\sigma^-$ circular polarizations, is independent of the atomic ground state's magnetic quantum number, $M$: $\delta(M, \sigma^+) - \delta(M, \sigma^-) = - 2 \,g_{F'}\,\frac{\mu_B B}{\hbar}$. Such a pair of counter-propagating beams will have imbalanced scattering rates that push the atom in one direction. The direction depends on the excited state $g$-factor, the detuning of the light, and the relationship between the polarizations and the orientation of the magnetic field. With the correct polarizations and orientation of a magnetic field gradient, the beams will always push the atom toward the point of zero magnetic field. If the excited state is magnetically insensitive, this imbalance disappears. A simple rate-equation treatment shows no magneto-optical forces for a $g_{F'} = 0$ system \cite{Tarbutt2015}.

    Since molecular MOTs usually run on transitions with small excited-state Landé $g$-factor, $g_{F'}$, there has been a long-standing question as to whether a MOT is possible using a state with $g_{F'}=0$ \cite{McCarron2015,Tarbutt2015}. Some calculations suggest magneto-optical forces can still be generated in the special $F'=0$ case \cite{Devlin2016}, but the forces are not well understood. One experimental observation in Na was explained by magnetic mixing with the magnetically sensitive excited states \cite{Nasyrov2001}. In this Letter, we demonstrate a MOT at low gradients and a continuously cooled and optically pumped magnetic trap (OPMT) at high gradients, using only the $F'=3$ excited state in cesium, which has $g_{F'} \approx 0$.

    Most atomic MOTs have used type-I transitions where the ground state angular momentum, $F$, is smaller than the excited state angular momentum, $F'$. Type-I MOTs generally use cycling transitions that can produce strong forces. MOTs of molecules require the use of a type-II transition, $F\ge F'$, to avoid loss into higher rotational levels. Dark states that scatter no light complicate the story of type-II MOT operation \cite{Tarbutt2015}. They also change the dynamics of sub-Doppler cooling mechanisms that have been key enablers of experiments with ultracold atoms. On a type-II transition, sub-Doppler cooling requires blue detuning \cite{Grynberg1994}. In addition to reaching cold temperatures  \cite{Boiron1996}, this blue-detuned (gray) molasses is appealing in that the large dark-state population reduces light-induced loss and repulsive forces, both of which limit density. Blue-detuned MOTs have been demonstrated for both atoms \cite{Jarvis2018, Bothwell2026} and molecules \cite{Burau2023,Jorapur2024,Li2024,Li2025,Yu2026,Hallas2026,Zeng2026}. We show that a blue-detuned MOT can run on a $g_{F'}=0$ transition. We also measure the forces responsible for producing the MOT on two different transitions---the main $\ra{3}{3}$ transition and the repumping transition $\ra{4}{3}$. In this case, without any cycling transition, the ``repumping'' transition supplies a substantial fraction of the force in the MOT.

    \begin{figure}%[t]
  %\centering
  \includegraphics[width=0.48\textwidth]{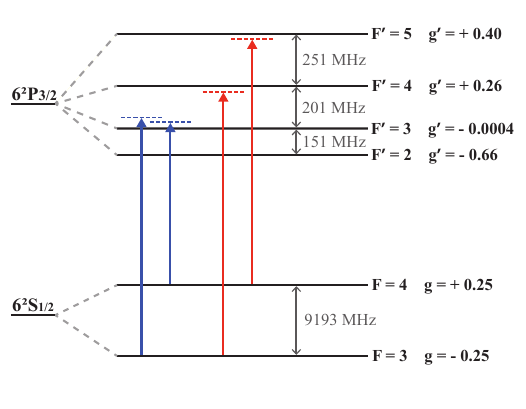} 
\caption{Hyperfine structure of the cesium $D_2$ line.  Land\'e $g$-factors are given
at the right of each level along with the hyperfine splittings at the left. The two
manifolds are not on a common scale.  For $F'=3$, $g_{F'}=-4\times10^{-4}$. Blue: type-II transitions used
here. Both ground levels couple to $F'=3$. Red: the type-I transitions, $\ra{4}{5}$ and the hyperfine repump $\ra{3}{4}$, used for comparison.
\cite{SteckCs}}
    \label{fig:CsD2}
\end{figure} 
            
            All the measurements are performed on the Cs $D_2$ line, $6S_{1/2} \rightarrow 6P_{3/2}$, at 852.35\,nm, with natural linewidth $\Gamma / (2\pi) = 5.23\,\rm{MHz}$. The relevant atomic structure is summarized in FIG. \ref{fig:CsD2}. The excited state has four levels, $F'=2,3,4,5$, with large enough splittings to allow us to isolate the effect of the $F'=3$ state. This state has a Land\'e $g$-factor $g_{F'} = -4\times10^{-4}$ that is purely due to the nuclear magnetic moment \cite{SteckCs}. Writing the projection as $g_{F'} = c_J\,g_J + c_I\,g_I$ with $c_J = [F'(F'+1) - I(I+1) + J(J+1)]/[2F'(F'+1)]$, the coefficient $c_J$ vanishes identically for $I=7/2$, $J=3/2$ and $F'=3$, leaving $g_{F'} = g_I$, exactly. Both ground levels couple to $F'=3$, so the two transitions used share this magnetically insensitive excited state. 

\begin{figure}
  \includegraphics[width=0.48\textwidth]{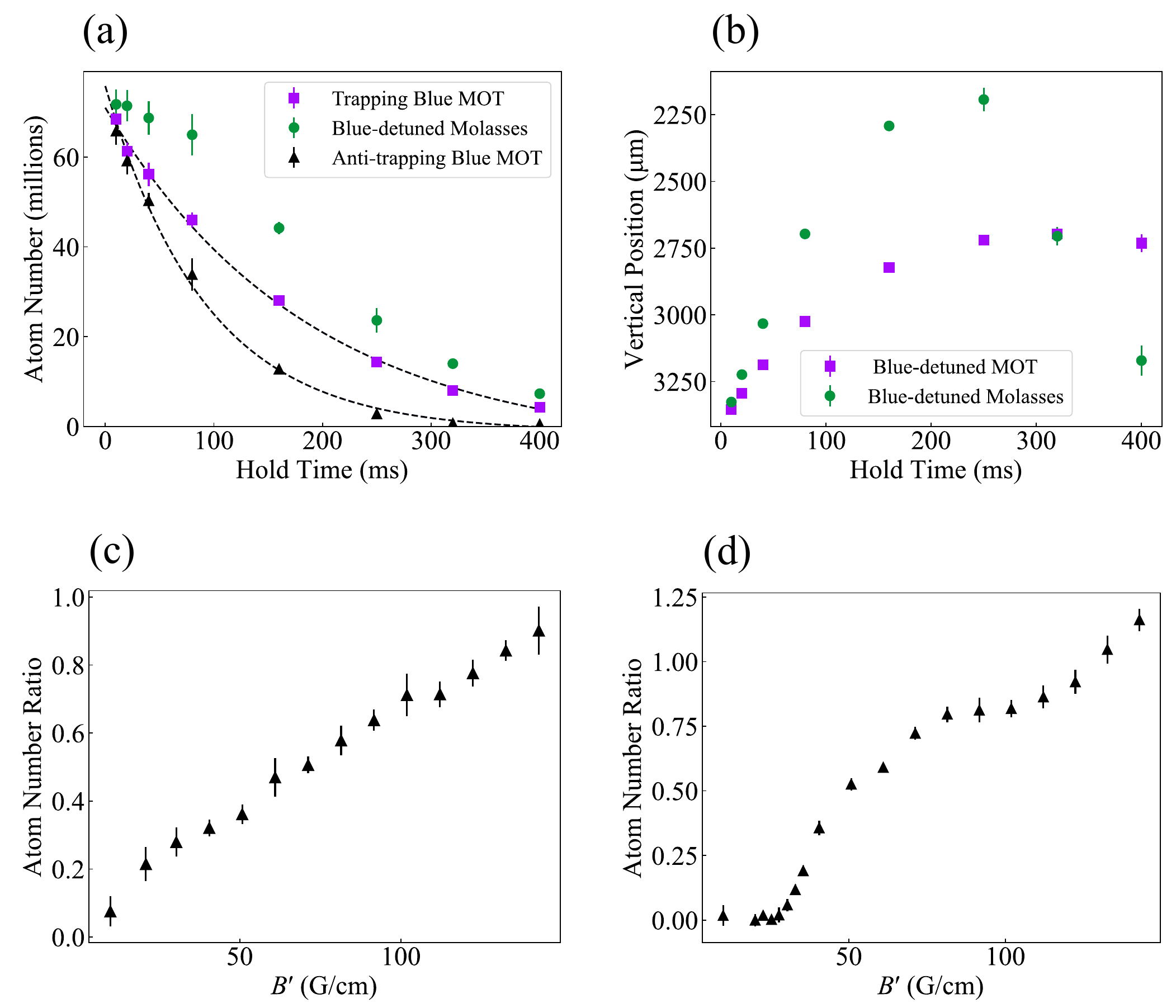} 
  \caption{
  Demonstrating a MOT. (a) Atoms are held in a blue-detuned molasses for a variable hold time with no gradient (green circles), with 20\,G/cm gradient in the trapping direction (purple squares), or 20\,G/cm gradient in the anti-trapping direction (black triangles). The molasses shows a non-exponential decay as atoms diffuse out of the trapping beams after an initial period with no loss. (b) The vertical position versus hold time for the MOT (purple squares) and molasses (green circles). The MOT moves in an overdamped motion to a fixed position while the molasses drifts and then accelerates to a terminal velocity, as expected. (c) The ratio of atoms remaining after 300\,ms with the gradient in the anti-trapping direction versus the trapping direction. The magnetic trapping force steadily increases in importance as the gradient increases, though the atom number ratio never reaches 1, suggesting the light still contributes meaningful trapping even at 150\,G/cm. (d) The atoms are held in the trap for 200\,ms, then an additional 100\,ms either turning off the light or leaving it on. The ratio of the atom number with light OFF over light ON is plotted. The ratio exceeds 1 for extremely high gradients because of the absence of light-assisted loss in the light-off experiments. 
  }
  \label{fig:MolvsMOT}
\end{figure}
            We briefly describe the experimental sequence. (For more details, see the supplementary information.) We initially load a standard red-detuned type-I MOT of $^{133}$Cs atoms from a thermal atomic beam. The MOT is formed by three pairs of counterpropagating beams with appropriate circular polarizations. We load up to $5\times10^{8}$ atoms in the red MOT and then compress the cloud by ramping up the gradient while ramping down the MOT intensity and increasing the detuning. Finally, we apply optical molasses with polarization-gradient cooling (PGC).
            
            After PGC, the 20$\;\mu$K cloud is transferred to the blue-detuned type-II trap. This trap is formed using $F'=3$, driven from both ground levels, $\ra{3}{3}$ and $\ra{4}{3}$, with varying detunings and gradient. The type-I and type-II traps both use the same three retro-reflected paths, the same quadrupole coils, and the same imaging system. 

          \begin{figure*}[t]
          \centering
          \includegraphics[width = \textwidth]{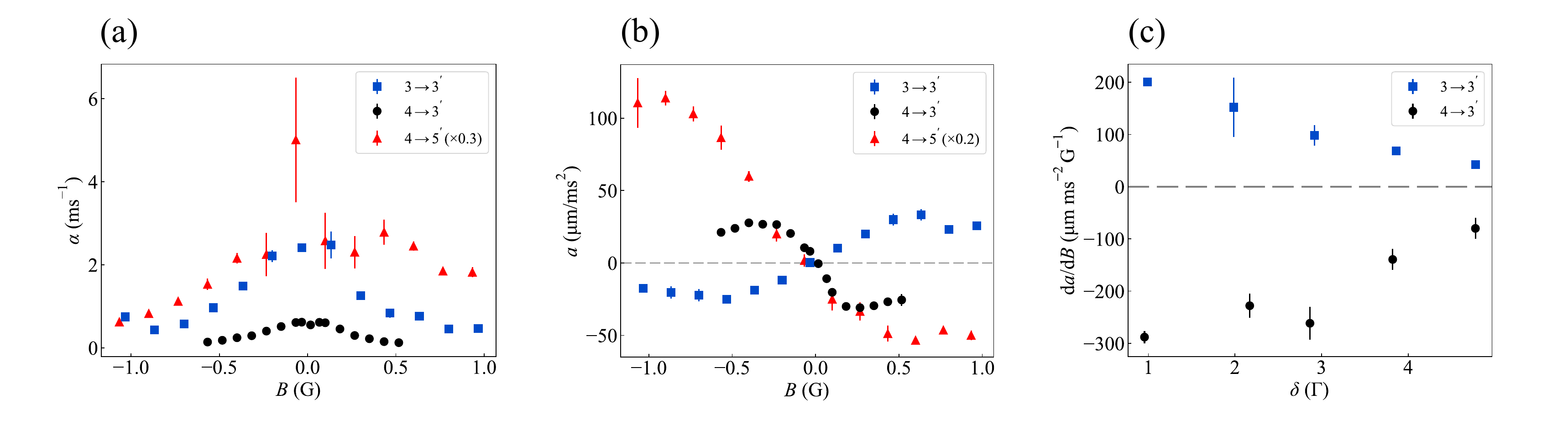}
          
          \caption{\label{fig:force}
          Damping rate and force versus magnetic field. The (a) damping rate, $\alpha$, and (b) acceleration, $a$, are plotted versus the uniform bias field $B$ for the blue-detuned  $\ra{3}{3}$ (squares) and $\ra{4}{3}$ (circles) light at $\delta=+3.9\,\Gamma$ and for the red-detuned type-I $\ra{4}{5}$ at a detuning of $-3.9\Gamma$ (triangles, scaled by 0.3 for $\alpha$ and 0.2 for $a$). Each point is obtained from a fit of $v(t)=v_\infty + (v_0 - v_\infty)e^{-\alpha t}$, with $a=\alpha v_\infty$. The dashed line in (b) marks $a=0$. (c) Force slope $da/dB$ at $B=0$ versus detuning $\delta$. The $\ra{3}{3}$ slope is nonzero and has the opposite sign to the $\ra{4}{3}$ slope. Both decrease in magnitude rapidly with increasing $\delta$.}
        \end{figure*}
            
            The handedness of circular polarization that produces the conventional restoring force depends on the angular momenta $F$ and $F'$, the signs of $g_{F'}$ and $\Delta$, and the orientation of the field gradient. For the red-detuned type-I trap with $g_{5'} = +0.40$, the conventional polarization configuration is used. Most blue-detuned MOTs require the opposite circular polarization to a red-detuned MOT. Rather than changing the circular polarization, we change the orientation of the gradient, which simplifies the optical setup compared to other blue-detuned MOT experiments. The MOT forms with the orientation opposite to that of the type-I trap using a gradient of 20\,G/cm, with a transfer efficiency up to $50\%$. In the absence of a gradient, the optical molasses has a lifetime comparable to the MOT lifetime, but with a cloud that drifts in its center coordinate throughout that time. (FIGs. \ref{fig:MolvsMOT}(a) and (b)). 

            With the opposite gradient, we find a surprising result. At low gradients, a small cloud survives the anti-trapping forces. The lifetime for the cloud in the anti-trapping direction is $93\pm 5$\,ms, half of that in the trapping direction ($186\pm 13$\,ms), as seen in FIG. \ref{fig:MolvsMOT}(a). These forces would normally be expected to grow with the magnetic gradient. The anti-trapping to trapping-direction atom number ratio is shown in FIG. \ref{fig:MolvsMOT}(c). As the magnitude of the gradient grows, so does the number of atoms trapped by the anti-trapping gradient. For gradients over $120\;{\rm G/cm}$, the number of atoms in the ``anti-trapping'' direction is at least 75\% of the number in the trapping direction. This suggests magnetic trapping forces become dominant at high gradients. 
            
            To further explore the nature of the trap, we hold for 200\,ms and then turn the light off, keeping the gradient unchanged for another 100\,ms. The ratio of final atom number in this sequence (light OFF) to atom number from 300\,ms in the trap (light ON) is plotted in FIG. \ref{fig:MolvsMOT}(d). Below 30\,G/cm the atoms are completely lost, confirming there is a true magneto-optical trap. This is expected, since 24\,G/cm is the threshold to support Cs atoms against gravity in the most magnetically trappable hyperfine state, $F=4,m_F=4$. From 30\,G/cm to 50\,G/cm, the number rises, but is below 0.5. At 50\,G/cm, more than half of the atoms are retained, even though only 5 out of 16 ground hyperfine states can be supported against gravity by a 50\;G/cm gradient. This suggests that optical pumping in the MOT favors magnetically trappable states and that magnetic forces provide a substantial fraction of the trapping force above 50\,G/cm. This optical pumping is a direct result of $g_{F'} = 0$ and blue detuning. Since the excited state does not shift, each transition frequency shifts only by the Zeeman shift of the ground state. A magnetically trappable state moves up in energy in the field, so its transition moves further from the blue-detuned light by an amount proportional to how strongly the state is trapped. Atoms in these states therefore scatter fewer photons and are pumped out less often, so population builds up in the most trappable states.
            
            To achieve the MOT at low gradients, we work with a large detuning for the $\ra{3}{3}$ transition ($5.5\Gamma$) and with the $\ra{4}{3}$ light on resonance. To understand why this odd combination is required for clear detection, we study the magneto-optical forces directly. In a MOT, the force depends on position only through the local magnetic field, $F(x)=F(B(x))$. We measure the force as a function of magnetic field, following the method of Li et al. \cite{Li2024}. In brief, the blue-detuned MOT beams are applied in the presence of a uniform bias field instead of the quadrupole. (See supplement for sequence details.) 
             The MOT light is turned on for a variable time $\tau$, and the velocity of the cloud is measured as a function of $\tau$ through time-of-flight imaging. We verified that in the absence of either the magnetic field or the light, there is no measurable force. To observe the force due purely to $\ra{3}{3}$, we remove the $\ra{4}{3}$ light from the horizontal MOT axes, putting it all in the vertical beams. The applied bias field points in the horizontal plane at a 45$^\circ$ angle to each MOT axis. For the $\ra{4}{3}$, we do the reverse, removing the $\ra{3}{3}$ light from the horizontal axes.

\begin{figure*}[t]
  \includegraphics[width=\textwidth]{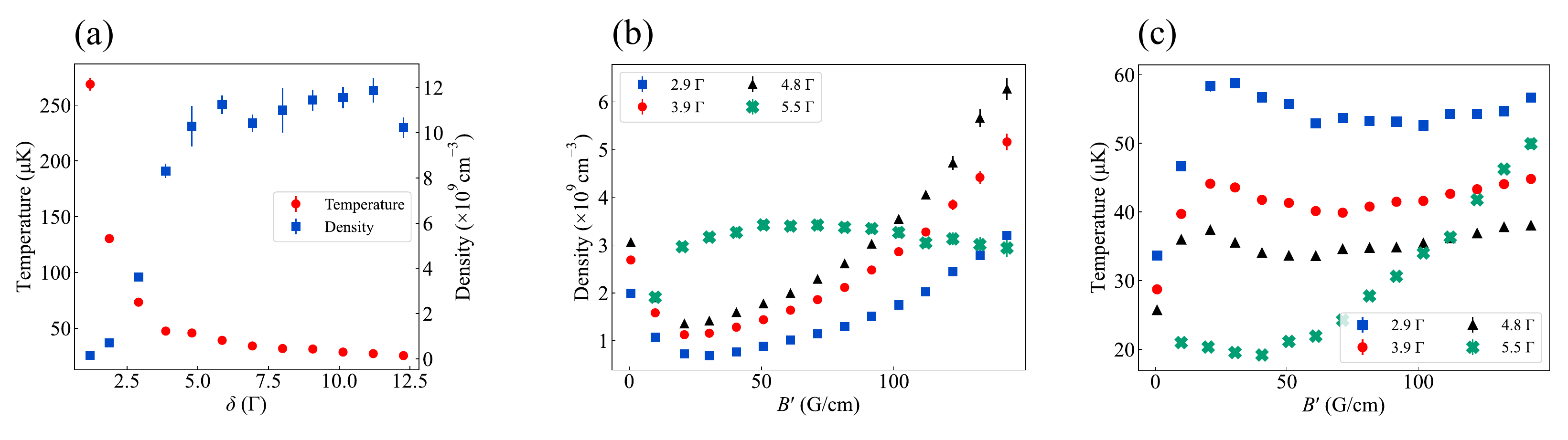}
  \caption{
  Characterization of the optically pumped magnetic trap (OPMT). (a) Temperature (red circles, left axis) and peak density (blue squares, right axis) versus the detuning, $\delta$, at $B'= 150 $\, G/cm. Densities are calculated from the atom number and the in-trap widths obtained by time-of-flight imaging. (b) Peak density and (c) temperature versus field gradient $B'$, for blue detunings $\delta= 2.9\Gamma$, $3.9\Gamma$, and $4.8\Gamma$ on  $\ra{3}{3}$ and a constant detuning of $+3.8\Gamma$ for $\ra{4}{3}$. The point at $B'=0$ is the cloud held in the molasses light with the field off for the same time. Error bars for individual measurements are almost all smaller than the marker. An overall 10\% magnification calibration uncertainty is not reflected in the error bars, since it has no impact on the relative magnitudes between points.}
  \label{fig:bmot}
 \end{figure*}

        In the blue-detuned MOT, atoms sit well below the Doppler temperature, so we only consider the regime of small velocities. Applying a constant force along with damping leads to a terminal velocity, $v_\infty$. At fixed $B$, we expand the force to first order in velocity, $F(B,v)\approx F(B,0)+(\partial F/\partial v)|_{v=0}\,v $, so that the center-of-mass velocity obeys $\dot v= -\alpha(B)\,v+a(B)$, with $a(B) = \frac{F(B,0)}{m}$ and $\alpha(B)= -\frac{1}{m}\frac{\partial F}{\partial v}\bigg|_{v=0}$. We fit $v(\tau)=v_\infty+(v_0-v_\infty)e^{-\alpha \tau}$ to obtain $\alpha(B)$ and $a(B)=\alpha v_\infty$.

            The results in FIGs.~\ref{fig:force}(a) and \ref{fig:force}(b) show the damping rate $\alpha$ and the acceleration $a$ for both transitions to the magnetically insensitive excited state, together with the conventional $\ra{4}{5}$ transition of the red MOT. All three measurements were performed at approximately equal intensities with a detuning of magnitude $3.9\,\Gamma$---blue detuned for the $F'=3$ transitions and red detuned for the $\ra{4}{5}$ transition. The damping versus $B$ curves in \ref{fig:force}(a) for $\ra{3}{3}$ and $\ra{4}{3}$ have similar shapes, with the latter being about three times smaller at all fields. This matches the branching ratio expectation of the $F'=3$ state, which is three times more likely to decay to the $F=3$ than the $F=4$ ground state. The damping for the conventional MOT transition is roughly three times stronger than for the $\ra{3}{3}$.

            The $B$-dependent force is represented in terms of the equivalent acceleration it causes in FIG. \ref{fig:force}(b). We see that both transitions to $F' = 3$ have similar maximum force strengths, which are an order of magnitude weaker than the one from the type-I $\ra{4}{5}$ transition. The sign of the force in the $\ra{3}{3}$ transition is opposite to the force of the $\ra{4}{5}$ transition. This is consistent with the fact that we find a type-II MOT with the gradient orientation opposite to that in the type-I MOT.  
            That the two transitions produce forces with similar magnitudes but opposite signs explains why we need to tune the $\ra{4}{3}$ light to resonance, where it would produce no force. (Our setup makes it impossible to use opposite polarizations for the two $F'= 3$ transitions.) Since the only magnetic sensitivity in the system is in the ground states, it's reasonable that the two transitions with opposite-sign ground-state g-factors give opposite-sign forces.

            In FIG. \ref{fig:force}(c), we extract the slope of the acceleration curve at $B=0$ for a variety of detunings. This is the most relevant factor for the single-particle physics of a MOT, determining the spring constant of the trap. The shrinking magnitude of the magneto-optical force with increasing detuning is a clear sign that each transition's force is due to the magnetically insensitive $F'=3$ state, rather than far off-resonant coupling to magnetically sensitive states. Nasyrov et al. \cite{Nasyrov2001} reported a MOT running on the $\ra{1}{0}$ transition of Na. However, the mechanism involved direct mixing of the $F'=0$ and $F'=1$ states by the magnetic field. The splitting to the nearest state for cesium ($F'=2$) is ten times larger than the $0'/1'$ splitting in Na. 
            
            We also compare our results to simulations of the optical Bloch equations including only the $F=3$ ground state and $F'= 3$ excited states, which show forces qualitatively similar to those we measure. The magnitudes agree, indicating that the MOT does not rely on magnetic state mixing. Simulations using only rate equations have a vanishingly small force, showing that ground-state coherences are a key component. Changing the sign of the ground-state g-factor changes the sign of the force, confirming ground-state Zeeman shifts to be the source of the forces. (See supplement for simulation details.)

           In FIG. \ref{fig:bmot}, we study the system at detunings and gradients where the trap is almost entirely OPMT in character. FIG. \ref{fig:bmot}(a) shows temperature and density, measured using time-of-flight absorption imaging, as a function of detuning at $B' = 150\;{\rm G/cm}$. Between detunings of $2.5\Gamma$ and $5\Gamma$, the temperature drops and then stabilizes, while the density rises rapidly. Temperature and density are both roughly stable for detunings of $5\Gamma$ to $10\Gamma$. Above $11.2\Gamma$, the density drops rapidly, becoming unmeasurable above $13\Gamma$. This corresponds to $-25\Gamma$ detuning from the magnetically sensitive $\ra{3}{4}$ transition. The anti-trapping forces from this transition likely overwhelm the weak trapping forces here while diminishing the optical pumping into magnetically trappable states.

             We systematically study density and temperature as we vary the strength of the magnetic gradient across a variety of detunings. The density and temperature data are shown in FIG. \ref{fig:bmot} (b) and (c), respectively. All measurements shown as solid shapes were taken with the $\ra{4}{3}$ detuned $+3.8\,\Gamma$ from resonance. Given the opposite signs for the magneto-optical forces due to the $\ra{4}{3}$ and $\ra{3}{3}$ transitions, we should expect near cancellation for all data points. For low to moderate gradients, from 0\,G/cm up to 30\,G/cm, the magnetic field disrupts the sub-Doppler cooling. This heating is not compensated by strong magneto-optical forces and therefore leads to a reduced density compared to the initial molasses. Above 30\,G/cm, where magnetic trapping began to play a role, the density trend reverses, increasing due to the same magnetic trapping forces. For gradients above 50\,G/cm, the magnetic trapping force dominates and the cooling mechanism stabilizes, leading to increasing density. There is no sign of this increase slowing up to 150\,G/cm, the peak gradient our coils can produce. While increasing density with increasing gradient in a magnetic trap is not a surprise, the temperature is nearly constant from 30 G/cm to 150 G/cm. This shows that the sub-Doppler mechanism continues to cool well even at high gradient, which is consistent with the observations of Rb blue-detuned MOTs in \cite{Jarvis2018}.

             The green X's correspond to the optical parameters of the MOT shown in FIG. \ref{fig:MolvsMOT}. We see different behavior here with the density increasing sharply between 0 and 30\,G/cm, then stabilizing above 30\,G/cm where we see a smooth transition from MOT to an OPMT.

             In conclusion, we've demonstrated a magneto-optical trap purely using an excited state with $|g_{F'}| < 10^{-3}$, showing that the $g_{F'} = 0$ case does allow for a MOT. This is supported by simulations using only the $F'=3$ state where we set the g-factor to exactly zero. Simulations also show that ground-state coherences and Zeeman shifts are the key quantities producing the magneto-optical forces. We also found an unusual magnetic trapping regime where the trapping forces are largely magnetic, though the atoms are continually cooled and pumped to magnetically trappable states by the light. While a $g_{F'} =0$ MOT is possible, measurements of the magneto-optical forces as a function of the magnetic field show that these MOTs are weaker than those run on a transition with weak magnetic sensitivity, such as those seen in molecular MOTs.

             \begin{acknowledgements}
             We acknowledge technical assistance from Nabeel Rasheed and helpful discussions with Connor Holland, Boris Braverman, and David DeMille. This work was supported by the Institute for Quantum Computing, the Gordon and Betty Moore Foundation,
             the Natural Sciences and Engineering Research Council of Canada, 
             and the Transformative Quantum Technologies Program of the Canadian Institute for Advanced Research.
             \end{acknowledgements}

        % ============================================================
% References
% ============================================================
\bibliography{bMOT}

\end{document}

\title{Supplemental Material for\\ 
``Magneto-Optical Trapping with a Magnetically Insensitive Excited State''}
\author{Forouzan Forouharmanesh}
\affiliation{Institute for Quantum Computing and Department of Physics and Astronomy, University of Waterloo,
Waterloo, Ontario N2L 3G1, Canada}

\author{Omar Hussein}
\thanks{These authors contributed equally to this work.}
\affiliation{Institute for Quantum Computing and Department of Physics and Astronomy, University of Waterloo,
Waterloo, Ontario N2L 3G1, Canada}

\author{Addison Okell}
\thanks{These authors contributed equally to this work.}
\affiliation{Institute for Quantum Computing and Department of Physics and Astronomy, University of Waterloo,
Waterloo, Ontario N2L 3G1, Canada}

\author{Paul Del Franco}
\affiliation{Institute for Quantum Computing and Department of Physics and Astronomy, University of Waterloo,
Waterloo, Ontario N2L 3G1, Canada}

\author{Maximus Jones}
\affiliation{Institute for Quantum Computing and Department of Physics and Astronomy, University of Waterloo,
Waterloo, Ontario N2L 3G1, Canada}

\author{Andrew Lagno}
\affiliation{Institute for Quantum Computing and Department of Physics and Astronomy, University of Waterloo,
Waterloo, Ontario N2L 3G1, Canada}

\author{Megan Byres}
\affiliation{Institute for Quantum Computing and Department of Physics and Astronomy, University of Waterloo,
Waterloo, Ontario N2L 3G1, Canada}

\author{Alan O. Jamison}
\email[Corresponding author: ]{alanj@uwaterloo.ca}
\affiliation{Institute for Quantum Computing and Department of Physics and Astronomy, University of Waterloo,
Waterloo, Ontario N2L 3G1, Canada}
%\author{Second Author}
%\affiliation{Department of Physics and Astronomy, University of Waterloo, Waterloo, Ontario N2L 3G1, Canada}
\maketitle
\date{\today}

\section{Type-II MOT setup and sequence}
    
\begin{figure}%[t]
  %\centering
  \includegraphics[width=0.48\textwidth]{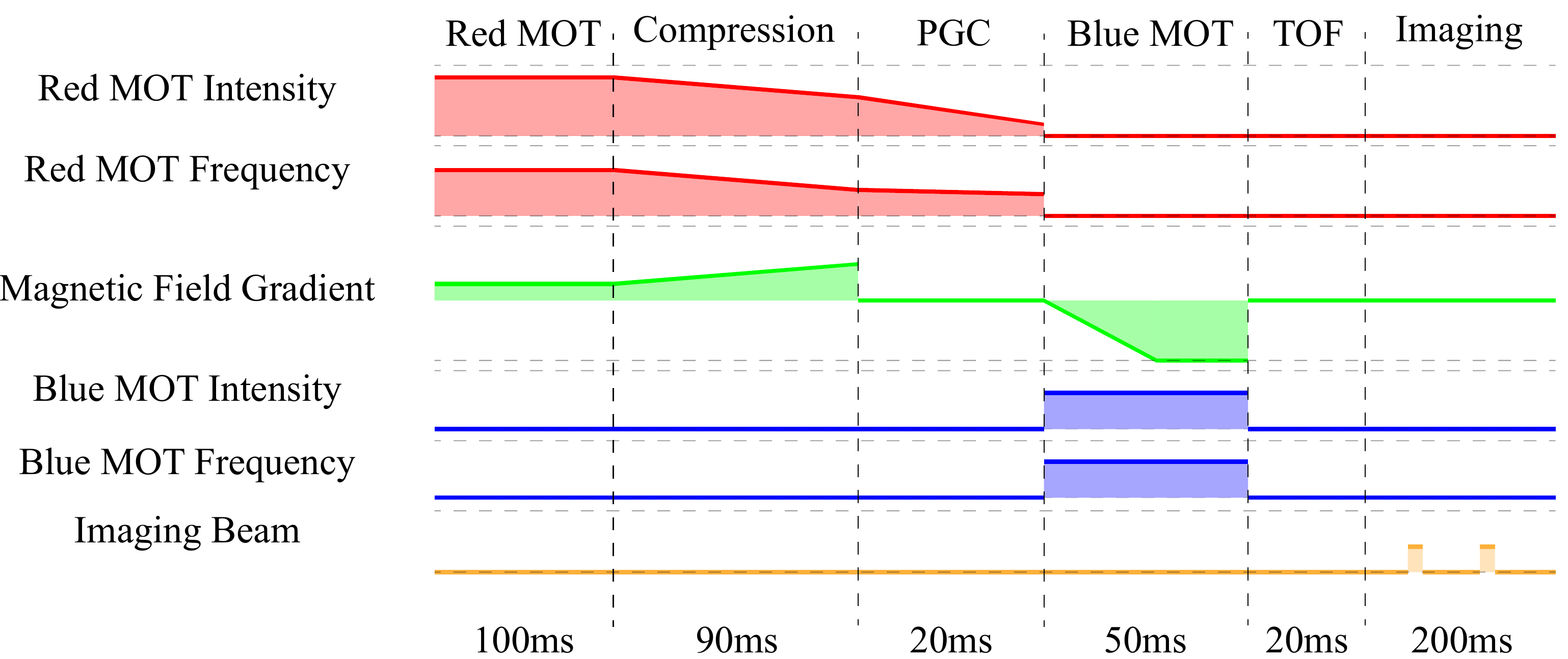} 
    \caption{Blue-detuned MOT timing sequence. A red-detuned type-I MOT is loaded for 100\,ms and compressed for 90\,ms by increasing the field gradient while the cooling intensity and frequency are ramped. The quadrupole field is then switched off for 20\,ms of polarization-gradient cooling(PGC). The cloud is transferred into the blue-detuned type-II MOT, where the gradient is reversed in sign and ramped to its final value, and held for 50\,ms. All light and fields are then switched off for a time-of-flight (TOF) expansion before absorption imaging. The two imaging pulses give the atom and reference images.}
    \label{fig:sequence}
 \end{figure}

    Figure~\ref{fig:sequence} shows the timing sequence. Throughout all steps, compensation coils keep the ambient field within 50\,mG of zero. We load a red-detuned type-I MOT of $^{133}$Cs from a thermal atomic beam, with the cooling light on $\ra{4}{5}$ at $\delta_{45}=-2.0\,\Gamma$, the repumping light on $\ra{3}{4}$ at $\delta_{34}=-3.4\,\Gamma$, and an axial gradient of $8.4$\,G/cm. We then compress the cloud for 90\,ms by ramping the gradient up while ramping the MOT intensity down and increasing the detuning to $\delta_{45}=-3.2\, \Gamma$. Next, we switch off the gradient and apply 20\,ms of polarization-gradient cooling (PGC), during which the intensity of the red-MOT beams is ramped down further. This gives a cloud at $\approx 20\,\mu$K.
    
    The lights for the red-detuned MOT and blue-detuned MOT are combined into the same beam paths using polarizing beam splitters. Variable retarders following the beam splitters set the same polarization for each beam when it is in use. This gives them the same circular polarization at the atoms. This is necessary because imaging is also combined into these paths and has to have the opposite polarization as the MOT. Since we cannot have opposite polarizations for the red- and blue-detuned MOTs, we reverse the direction of the current in the quadrupole coils using an H-bridge. Switching the variable retarders and the current direction takes 2\,ms. We then switch on the blue-detuned MOT light on $\ra{3}{3}$ and $\ra{4}{3}$ and ramp the gradient linearly to its final value, with the opposite orientation to the red-detuned MOT, and hold it there. The transfer efficiency from the PGC cloud is up to 50\%. For temperature and density measurements, the blue MOT stage lasts 50\,ms. Finally, we apply an optical pumping step of 1\,ms to pump all atoms into the $F=4$ ground state before imaging.

    For the type-II trap, the three incoming MOT beams have Gaussian intensity profiles with $1/e^2$ radii of 6.5\,mm. The total peak intensity at the atoms is 22.7 ${\text{mW}}/{\text{cm}^2}$, with 3.8 ${\text{mW}}/{\text{cm}^2}$ in the $\ra{4}{3}$ component and 18.9 ${\text{mW}}/{\text{cm}^2}$ in the $\ra{3}{3}$ component. The intensity is split about equally between the two horizontal axes and is doubled along the vertical axis, matching the axial field gradient, which is twice the radial gradient.
    
    We measure the temperature and density of the cloud by time-of-flight (TOF) absorption imaging. We switch off the light and the magnetic field and let the cloud expand freely for a variable time $t$. For a thermal cloud with an initial Gaussian width $\sigma_0$, the width evolves as $\sigma^2(t)=\sigma_{0}^2+\frac{k_BT}{m}\,t^2$. We fit the measured widths to this expression to obtain the temperature and initial width of each direction. From the atom number $N$ and the initial widths, we calculate the peak density $n_0=\frac{N}{(2\pi)^{3/2}\,\sigma_{0,x}\,\sigma_{0,y}\,\sigma_{0,z}}$.

  \begin{figure}%[t]
      %\centering
      \includegraphics[width=0.48\textwidth]{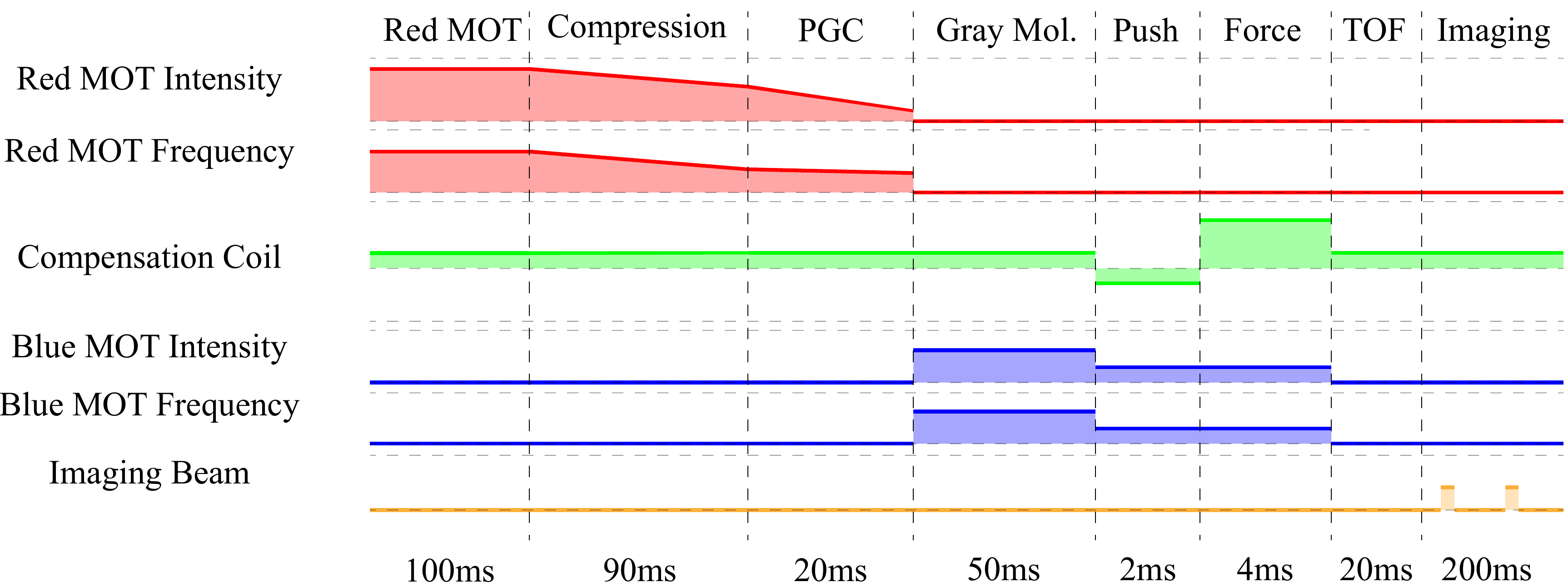}

    \vspace{2pt}
    \caption{Magneto-optical force measurement timing sequence. The red-detuned MOT, compression, and PGC are the same as in FIG. \ref{fig:sequence}. Compensation coils keep the ambient field within 50mG of zero during these steps as well as the gray molasses step using the type-II blue-detuned light. To give the atoms an initial push for the force measurement (necessary when the terminal velocity is within $30\,{\rm \mu m/ms}$ of zero), we change one pair of compensation coils to provide a non-zero bias to accelerate the atoms. We then change the bias field to the measurement value along that axis. The compensation coils produce a field at 45$^\circ$ to each of the horizontal MOT beams. After a time $\tau$ applying this force, the light is switched off to allow TOF and imaging.}
        \label{fig:forceSeq}
    \end{figure} 
    \section{Force measurement}

    Figure~\ref{fig:forceSeq} shows the sequence used to measure the magneto-optical force. The red-detuned MOT loading, compression and subsequent PGC steps are the same as in the previous section. A short gray molasses step using the blue-detuned MOT beams follows the PGC. Immediately after the gray molasses stage, we switch on a uniform bias field $B$, produced by the compensation coils and pointing in the horizontal plane at approximately $45^\circ$ to the MOT beam axes, together with the MOT light. The light is applied for a variable force time $\tau$. Where the force is small, in particular near $B=0$, a short push pulse first gives the cloud a nonzero initial velocity $v_0$, so that the relaxation toward the terminal velocity remains visible. We then switch off the light and the bias field and image the cloud at several times of flight between 1.5 and 4\,ms. For each $\tau$, a linear fit of the cloud center versus time of flight gives the center-of-mass velocity $v(\tau)$.

\begin{figure}%[t]
      %\centering
      \includegraphics[width=0.48\textwidth]{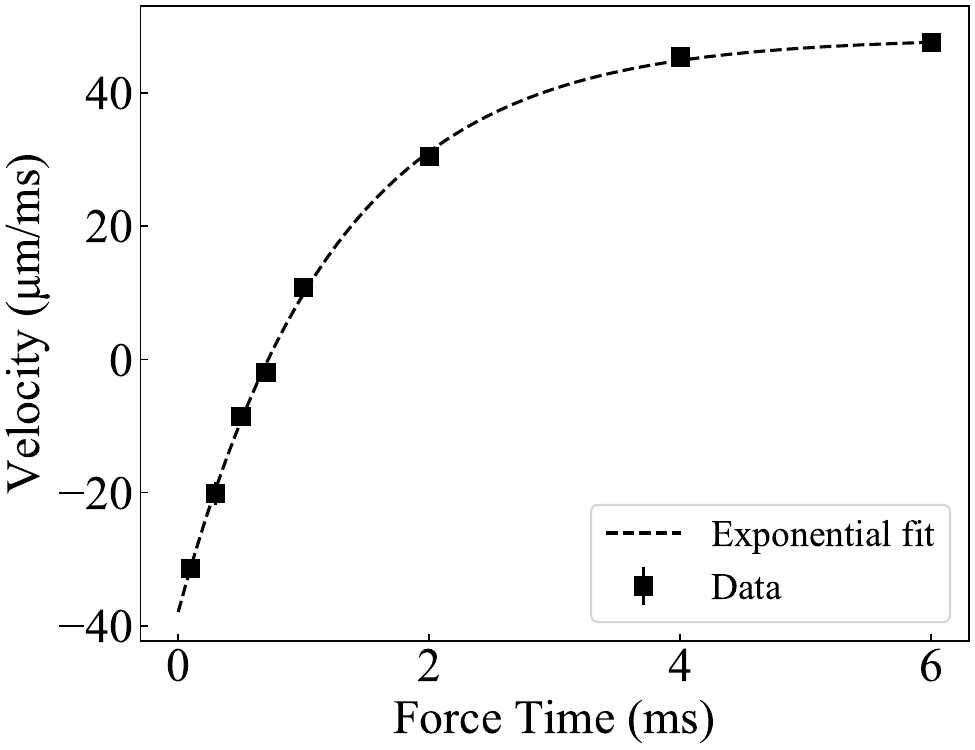}

    \caption{Extracting $\alpha$ and $a$. As described in the text, velocity is measured as a function of the force time, $\tau$. Representative data for the $\ra{3}{3}$ transition at a field of 0.6\,G and its fit to the exponential damping function are plotted. This sequence included a push prior to measurement using a -0.5\,G field. Error bars are smaller than the markers.}
        \label{fig:velocity_fit}
    \end{figure}

    Figure~\ref{fig:velocity_fit} shows a representative data set. Each point is obtained from 20 images, taken at four times of flight. The velocity relaxes from $v_0\approx 10\,\mu$m/ms to a constant value within $\approx 0.5$\,ms. We fit these data with the exponential relaxation given in the main text, which yields $\alpha=7.2\pm0.8$\,ms$^{-1}$ and $v_\infty=42.6\pm0.9\,\mu$m/ms, and hence $a=\alpha v_\infty=310\pm30\,\mu$m/ms$^2$. Each point in FIGs. 3(a) and 3(b) of the main text is obtained from one such data set at a fixed value of $B$.

    \begin{figure}%[t]
      %\centering
      \includegraphics[width=0.48\textwidth]{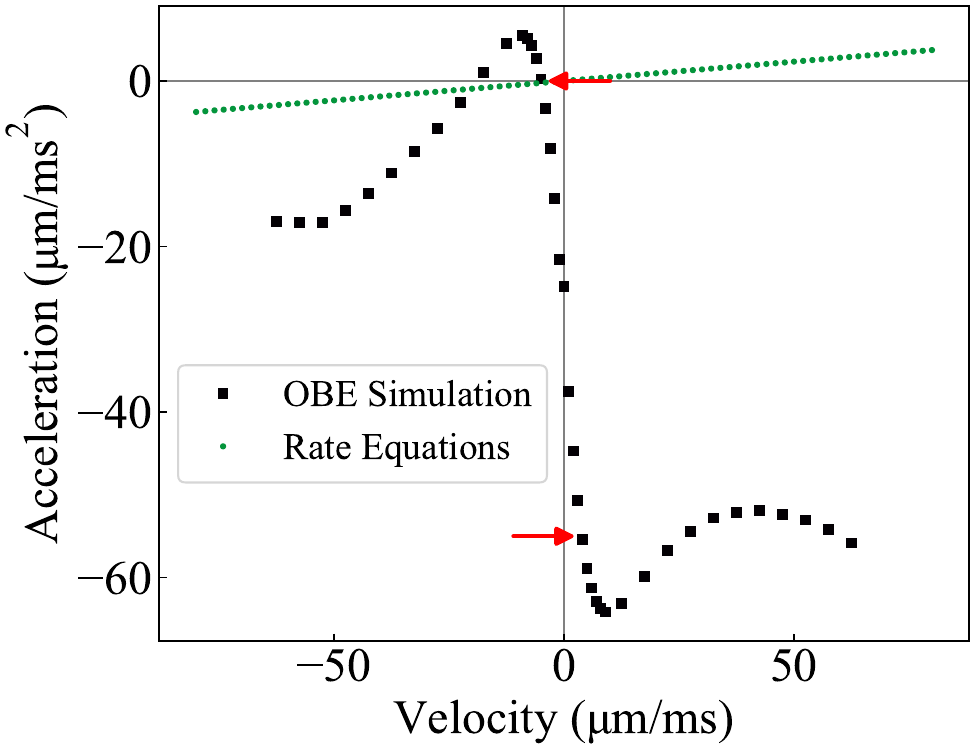}

    \caption{Results of optical Bloch equations simulation. The optical Bloch equations are used to calculate the average force as an atom traverses one full spatial period of the interference pattern formed by the two horizontal MOT beams and their retro-reflections, using the pyLCP libraries. The average force is converted to acceleration and plotted versus velocity for an ambient field of $B = -0.3\,{\rm G}$. The locking velocity---where force equals zero and $F(v)$ has a negative slope---will be the terminal velocity observed in the experiment. The upper arrow points to the terminal velocity. To obtain $\alpha$, the slope between the two points marked by arrows is found. This gives the acceleration due to the $B$-dependent force as $a = \alpha v_\infty$.}
        \label{fig:forceSimulation}
    \end{figure} 

    \section{Simulations}
    To get a more complete picture of the underlying mechanisms of this MOT, we simulate the force measurements with both rate equations and the optical Bloch equations using the pyLCP library \cite{pylcp2022}. To exclude the possibility of excited state mixing as discussed in \cite{Nasyrov2001}, we only include one ground-state $F$ level and one excited-state $F$ level (i.e., a closed $\ra{3}{3}$ transition). 

     \begin{figure}%[t]
      %\centering
      \includegraphics[width=0.48\textwidth]{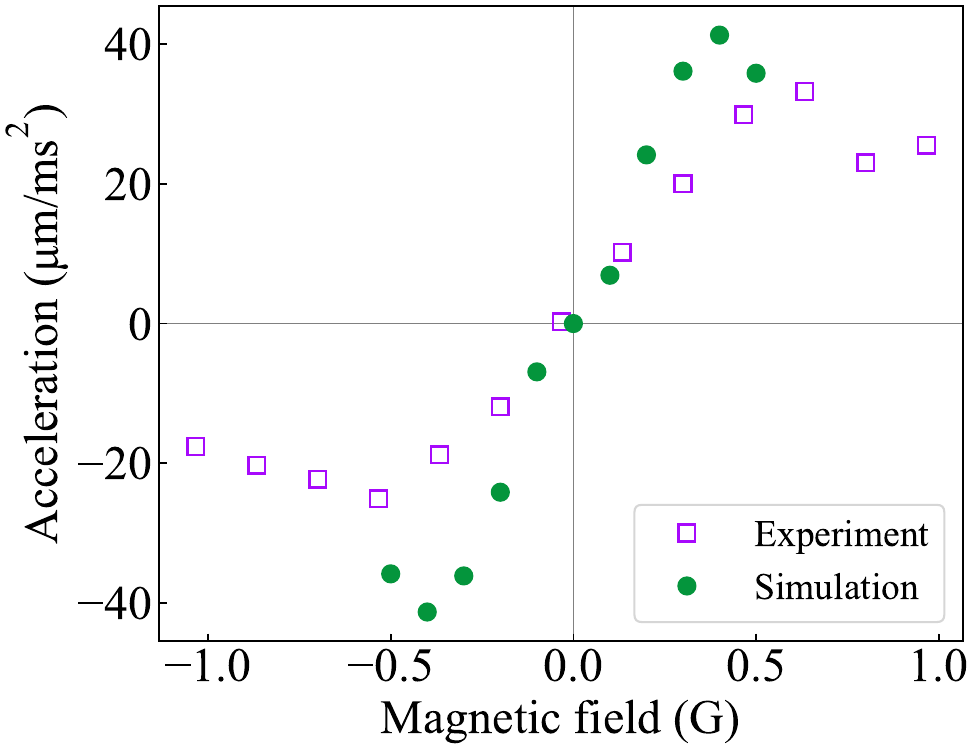}

    \caption{Simulated acceleration at $v=0$. Calculated $F(v)$ at fixed $B$ were fitted to get $v_\infty$ and $\alpha$ as described in FIG. \ref{fig:forceSimulation}. The product $a = \alpha v_\infty$ is plotted versus magnetic field. This procedure mimics the measurement process in the experiments. The experimental data (for the $\ra{3}{3}$ transition) are also plotted to show the rough agreement in scale and field of max force for simulations containing only the $F=3$ ground state and $F'=3$ excited state. This shows that excited state mixing is not necessary to produce forces of the size seen in our measurements. The absence of the other hyperfine manifolds from the calculations accounts for the lack of good quantitative agreement.}
        \label{fig:expvssim}
    \end{figure}

    We calculate force versus velocity for a fixed magnetic field (FIG.~\ref{fig:forceSimulation}). The curves from these simulations for different fields are then used to extract $\alpha$ and $a$ as functions of $B$. The rate equation simulations give dramatically smaller forces than the experiments. This shows the importance of coherences to the magneto-optical force mechanism. As such, we only discuss the optical Bloch equations results in detail.
    
    The simulated locking velocities (i.e., velocity where the force goes to zero with a negative slope through zero) are 4-5 times smaller than those we measure. We treat this as an approximate scale factor for connecting velocities between simulation and experiment. Our experiments involved starting the atoms $\sim30\,{\rm \mu m/ms}$ away from their terminal (locking) velocity. Because of the factor of 4-5 discrepency between locking velocities in the simulations versus the experiments, we divide to convert this to an effective velocity in the simulation: $30/4.5 \approx 7\,{\rm \mu m/ms}$. As such, we find the average slope between the simulated locking velocity and the point closest to $v=0$ that is $7\,\mu{\rm m/ms}$ from the locking velocity (arrows in FIG. \ref{fig:forceSimulation}). This discrepancy in velocities is discussed below.
    
    Simulating with one ground and one excited $F$ level changes the effective coupling strengths of the transitions. Since the $F' = 3$ level branches 75\% to $F=3$, this would make a particularly large deviation between the $\ra{4}{3}$ simulations and data, so we focus on the $\ra{3}{3}$. We find curves for $\alpha$ and $a$ that are qualitatively similar to those from our data. The damping coefficient, $\alpha$, for the $\ra{3}{3}$ transition is 3-4 times larger than the measured values, but the values for acceleration, $a$, are close to experimental values (FIG.~\ref{fig:expvssim}). The relationship between the direction of the field and the direction of the applied force matches that seen in experiments. Changing the sign of the ground-state $g$-factor changes the sign of the relationship between field and force, showing that ground-state Zeeman shifts are the source of the field-dependent force. No significant difference is seen between simulations with the $g$-factor set to exactly zero versus the real value of $-4\times10^{-4}$. This further confirms that ground-state Zeeman shifts lead to the MOT restoring force.

\bibliography{bMOT}